\documentclass[11pt,twocolumn]{article}

\usepackage[a4paper,margin=1.80cm,columnsep=0.70cm]{geometry}
\usepackage[T1]{fontenc}
\usepackage[utf8]{inputenc}
\usepackage{newtxtext,newtxmath}
\usepackage{microtype}
\usepackage{amsmath,bm}
\usepackage{slashed}
\usepackage{booktabs,tabularx,array,multirow}
\usepackage{graphicx}
\usepackage{float}
\usepackage{xcolor}
\usepackage{enumitem}
\usepackage{cite}
\usepackage{hyperref}
\usepackage{flushend}
\usepackage{authblk}
\usepackage{ulem}

\hypersetup{
  colorlinks=true,
  linkcolor=blue!45!black,
  citecolor=blue!45!black,
  urlcolor=blue!45!black,
  pdftitle={Chiral symmetry and its restoration in neutron stars: from quarks to hadrons},
  pdfauthor={Bikai Gao}
}

\setlist{nosep,leftmargin=*}
\newcommand{\msun}{M_{\odot}}
\newcommand{\qq}{\langle\bar q q\rangle}
\newcommand{\Lag}{\mathcal{L}}
\newcommand{\dd}{\mathrm{d}}

\newcommand{\mBzero}{m_{\mathcal{B}0}}
\newcommand{\mpsizero}{m_{\psi 0}}

\newcolumntype{Y}{>{\raggedright\arraybackslash}X}
\usepackage{tikz}
\usepackage{tikz-feynman}
\usetikzlibrary{positioning}

\usepackage{eso-pic}

\AddToShipoutPictureFG{%
  \AtPageUpperLeft{%
    \put(\LenToUnit{\paperwidth-1.8cm},-\LenToUnit{1.2cm}){%
      \makebox(0,0)[r]{\small YITP-26-193}%
    }%
  }%
}

\title{Chiral symmetry and its restoration in neutron stars containing quark matter with parity doubling}

\author[1]{Bikai Gao\thanks{Corresponding author: \texttt{bikai@rcnp.osaka-u.ac.jp}}}
\affil[1]{Research Center for Nuclear Physics (RCNP), Osaka University,
Osaka 567-0047, Japan}

\author[2,3,4]{Masayasu Harada\thanks{ \texttt{harada@hken.phys.nagoya-u.ac.jp}}}
\affil[2]{Kobayashi-Maskawa Institute for the Origin of Particles and the Universe, Nagoya University, Nagoya, 464-8602, Japan}
\affil[3]{Department of Physics, Nagoya University, Nagoya 464-8602, Japan}
\affil[4]{Advanced Science Research Center, Japan Atomic Energy Agency, Tokai 319-1195, Japan}

\author[1,4]{Atsushi Hosaka\thanks{ \texttt{hosaka@rcnp.osaka-u.ac.jp}}}

\author[5]{Teiji Kunihiro\thanks{ \texttt{kunihiro@yukawa.kyoto-u.ac.jp}}}
\affil[5]{Yukawa Institute for Theoretical Physics, Kyoto University, 606-0892 Kitashirakawa Sakyoku, Kyoto, Japan}

\date{}

\newcommand{\cmh}[1]{{\color{blue}{#1}}}

\begin{document}
\raggedbottom
\twocolumn[
\begin{@twocolumnfalse}
\maketitle
\begin{abstract}
The origin of the nucleon mass is a fundamental problem of quantum
chromodynamics.  In the parity doublet model (PDM), the nucleon and its
negative-parity partner share a chiral invariant mass $m_0$, which
survives chiral symmetry restoration, while the chiral condensate
generates their mass splitting.  We review recent progress in
constraining $m_0$ from neutron star (NS) observations and in clarifying
its microscopic origin.  In the unified equation of state constructed
from the PDM and an NJL-type quark model connected through a
quark--hadron crossover, the NS observations, including the recent NICER
measurements of PSR~J0614$-$3329 and PSR~J1614$-$2230, constrain the
chiral invariant mass to $800\lesssim m_0\lesssim860$~MeV, implying that
a large fraction of the nucleon mass is insensitive to the chiral
condensate.  We then review a chiral quark--diquark model in which both
the parity doublet structure and the chiral invariant mass are generated
by gluon dynamics.  After chiral restoration, the model predicts a
nucleon parity doublet at ${\simeq}830$~MeV, consistent with the NS
window, together with an inverted mass hierarchy in which the
$\Sigma$ and $\Xi$ doublets become lighter than the nucleon.
\end{abstract}

\vspace{0.7cm}
\end{@twocolumnfalse}]

\section{Introduction}
\label{sec:intro}

The origin of the nucleon mass is one of the most fundamental open questions in nuclear and particle physics. Although the Higgs mechanism generates the masses of the current quarks, these masses account for only a few percent of the nucleon mass. The vast majority of the nucleon mass arises dynamically from the strong interactions described by quantum chromodynamics (QCD).
In the conventional picture this
dynamics is governed by the spontaneous breaking of chiral symmetry: the
nonvanishing quark condensate $\qq$ dresses the nearly massless current quarks into massive constituent quarks and sets the scale of the low-lying hadron spectrum \cite{nambu1961,hatsudakunihiro1994}.  Taken literally, this
mechanism ties essentially the entire nucleon mass to the chiral order
parameter, so that the mass would almost vanish when chiral symmetry is restored at
high temperature or baryon density.

There are, however, strong indications that this picture is incomplete.
Finite-temperature lattice QCD finds that positive- and negative-parity
baryons become degenerate across the chiral crossover while retaining a large
mass \cite{aarts2015,aarts2017,aarts2019}, and QCD sum-rule analyses reach a
compatible conclusion for the chiral symmetry restored vacuum
\cite{kimlee2022,lee2023}.  The trace anomaly of QCD provides a complementary perspective: even in the chiral limit, gluon dynamics generates a mass scaled by quantum effects, so a nonzero hadron mass remains fully compatible with vanishing current-quark masses and a vanishing chiral condensate.
\cite{ji1995}.  The nucleon
mass should therefore be resolved into two conceptually distinct components: a
density-dependent chiral variant part that originates in the chiral condensate,
and a chiral invariant part that survives after chiral symmetry restoration.

Historically, this qualitative statement had been 
realized into a
concrete  and  quantitative framework in the parity doublet model developed in Ref. \cite{detar1989},
where the nucleon
$N(939)$ and its chiral partner---usually regarded as $N^*(1535)$---are
embedded in a single chiral multiplet with an opposite assignment of chiral
charges, which   
naturally admits a chiral invariant mass 
$m_0$. This peculiar assignment of the chiral charges  was nicely named
the mirror assignment in 
a comprehensive paper \cite{jido2001}.
The condensate generates the mass splitting of the two parity
partners; when it vanishes they become degenerate at the finite mass
$m_0$ \cite{Fraga:2023wtd,Eser:2023oii,Eser:2024xil}.  This framework thus realizes the decomposition anticipated above and the possible range of $m_0$ has been studied in many works. The original analyses of the minimal model used the measured
decay width of $N^*(1535)\to N\pi$ as an input and pointed to a small
invariant mass, $m_0\simeq270$~MeV \cite{detar1989,jido2001}; yet once
the derivative interactions allowed by chiral symmetry are included in an
extended PDM, the same width and the nucleon axial charge are reproduced
for a wide range of $m_0$ 
\cite{yamazaki2019partner},
 leaving the parameter essentially undetermined; see also Ref.\cite{Gallas:2013ipa}.
Several further constraints on $m_0$ have been obtained from studies of dense matter\cite{hatsuda1989,zschiesche2007,dexheimer2008,Sasaki:2010bp,Paeng:2011hy,Benic:2015pia,motohiro2015,Recchi:2026sgo},  
 where the predicted nuclear matter incompressibility $K_0$ is found to strongly depend on both the chiral invariant mass $m_0$ and the form of the mesonic interactions: For instance,
Ref.~\cite{hatsuda1989} obtains a rather low value, $K_0\simeq143$ MeV with $m_0=270$ MeV, while
 quartic vector self-interactions are included, values $m_0\gtrsim800$ MeV are required to keep the incompressibility below $K_0\simeq400$ MeV \cite{zschiesche2007,dexheimer2008}. By contrast, including a $\sigma^6$ term in the scalar potential allows the empirical value $K_0\simeq240$ MeV to be reproduced over a much broader range  $500\lesssim m_0\lesssim900$ MeV \cite{motohiro2015}.

Neutron star (NS) observations provide additional constraints on $m_0$.  
Reproducing nuclear saturation properties requires a balance between the attractive and repulsive interactions, which determines the stiffness of the NS equation of state (EoS) for different values of $m_0$. As $m_0$ becomes larger, the corresponding EoS at supranuclear densities becomes softer, resulting in smaller NS radii and tidal deformabilities \cite{minamikawa2021eos}.  Therefore, the mass--radius relations and tidal deformabilities provided by
multimessenger astronomy translate directly into bounds on
$m_0$.  For a purely hadronic extended PDM: the tidal deformability inferred from GW170817 requires
$m_0\gtrsim500$~MeV, since a smaller invariant mass would make the EoS
too stiff \cite{yamazaki2019gw}.  A purely hadronic description, however,
cannot be trusted at the central densities reached in massive NSs, so the PDM was subsequently combined 
with the quark-matter description \cite{baym2018} where a Nambu--Jona-Lasinio (NJL) model 
\cite{hatsudakunihiro1994,Yuan:2023dco,Xia:2024wpz} including the Kobayashi-Maskawa-'t Hooft determinant describing the 
U(1)$_A$ anomaly \cite{Kobayashi:1970ji,Kobayashi:1971qz,tHooft:1976snw} 
 together  with the
repulsive vector interaction \cite{Kunihiro:1991qu,Kitazawa:2002jop} and the diquark interactions responsible 
for the color superconductivity
is employed, and thereby a smooth quark--hadron crossover is obtained.
Confronting the resulting unified EoS with GW170817,
the NICER radius measurements, and the existence of two-solar-mass
pulsars led to constraint $600\lesssim m_0\lesssim900$~MeV \cite{minamikawa2021eos}.  
Subsequent developments refined the crossover framework  by tracking the in-medium chiral condensates\cite{minamikawa2021condensates}, incorporating strangeness as well as the
$\mathrm{U}(1)_A$ anomaly \cite{gao2022anomaly,minamikawa2023symmetry},
and including the isovector scalar meson $a_0(980)$
\cite{kong2023a0,kong2024npr}.
These extensions were found to leave the overall constraint on $m_0$ not changed largely. On the observational side, each new measurement has narrowed the allowed range of $m_0$. The very recent radius measurement of the massive pulsar PSR J1614$-$2230 \cite{mauviard2026j1614} provides further independent support for a large chiral invariant mass as we will show later in this review article. 
These results all suggest that a substantial fraction of the nucleon mass is insensitive to the chiral condensate.

Such a large fraction of chiral invariant mass demands a microscopic explanation, since in
the hadronic PDM $m_0$ is a purely phenomenological input.  The final part
of this review presents a recently proposed explaination
\cite{gao2026quarkdiquark}: the chiral invariant mass originates from
quark-diquark description.  The scalar ($0^+$) and pseudoscalar ($0^-$) color-antitriplet
diquarks form a parity doublet of their own \cite{harada2020diquark}, with a
chiral invariant diquark mass generated by gluon dynamics, and a
gluon-induced, chiral invariant four-body quark--diquark interaction binds
the diquark and the remaining quark into a baryon.  The resulting composite
baryons are massive even for massless quarks, the two chiral representations
and the mirror assignment of the hadronic PDM emerge automatically rather than
being postulated, and the model reproduces the octet baryon spectrum and the
nucleon sigma terms with a minimal parameter set.  Most remarkably, after
chiral restoration the nucleon doublet is left at ${\simeq}830$~MeV,
essentially the value favored by the NS analyses.

The review is organized as follows.  Section~\ref{sec:pdm} introduces parity
doubling and the chiral invariant mass from traditional hadronic
description.  Section~\ref{sec:constraints} constructs the unified
equations of state---the PDM for hadronic matter, an NJL-type model for
quark matter, and the quark--hadron crossover connecting them---and
confronts them with multimessenger observations.  Section~\ref{sec:diquark} reviews the
chiral quark--diquark model, and Sec.~\ref{sec:summary} summarizes and lists open
directions.

\section{Parity doubling and the chiral invariant mass}
\label{sec:pdm}

\subsection{Mirror assignment}
\label{sec:mirror}

\begin{figure}[htbp]
    \centering
    \includegraphics[width=1\linewidth]{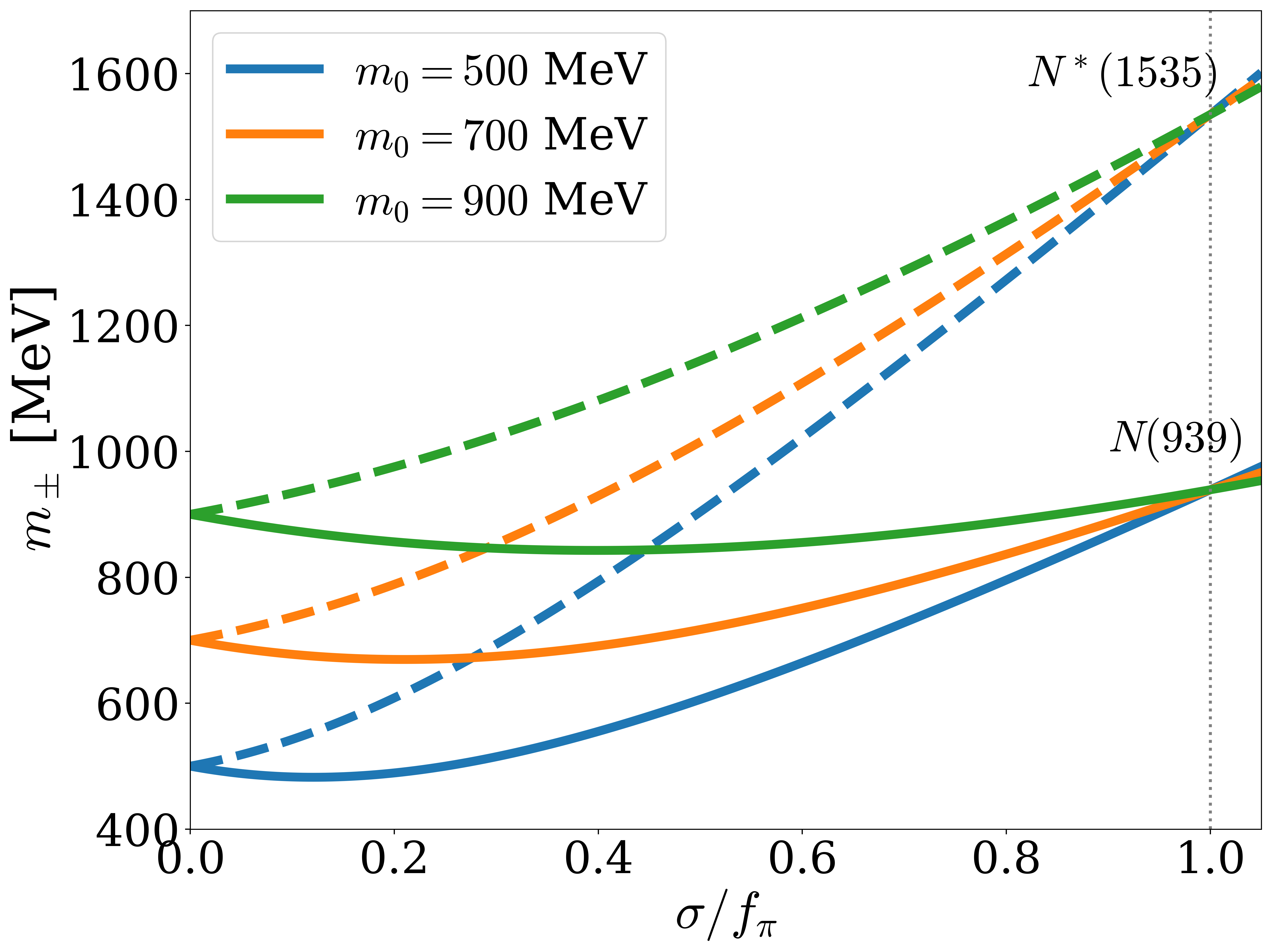}
    \caption{Masses of the parity partners $N(939)$ (solid) and
    $N^*(1535)$ (dashed) as functions of the chiral order parameter
    $\sigma$, Eq.~\eqref{eq:pdmmass}, for $m_0=500$, $700$, and
    $900$~MeV, with the couplings $g_{1,2}$ refitted to
    $(m_+,m_-)=(939,1535)$~MeV at each $m_0$.  The condensate generates
    the splitting of the two partners, while both states approach the
    chiral invariant mass $m_0$ as $\sigma\to0$; the dotted line marks
    the vacuum, $\sigma=f_\pi$.}
    \label{fig:parity}
\end{figure}

In the standard (``naive'') linear realization, a baryon field transforms in
the same way as the quarks under
$\mathrm{SU}(2)_L\times\mathrm{SU}(2)_R$, and its mass term
$m\bar\psi\psi$ is forbidden by chiral symmetry: the entire baryon mass must
be generated by the Yukawa coupling to the chiral order parameter, exactly as
in the quark-level Nambu--Jona-Lasinio picture.  Reference~\cite{detar1989} 
pointed out that, 
with two baryon fields, another realization is allowed.  Let the chiral components of $\psi_1$ and $\psi_2$
transform as
\begin{align}
 \psi_{1R}\to g_R\,\psi_{1R}, &\qquad \psi_{1L}\to g_L\,\psi_{1L},
 \nonumber\\
 \psi_{2R}\to g_L\,\psi_{2R}, &\qquad \psi_{2L}\to g_R\,\psi_{2L},
 \label{eq:mirror}
\end{align}
with $g_{L,R}\in\mathrm{SU}(2)_{L,R}$.  The opposite assignment of $\psi_2$
--- the mirror assignment --- permits the chiral invariant mass 
term~\footnote{Here, $\psi_1$ and $\psi_2$ have opposite parity. }
\begin{equation}
 \Lag_{m_0}=-m_0\left(\bar\psi_1\gamma_5\psi_2
 -\bar\psi_2\gamma_5\psi_1\right),
 \label{eq:m0term}
\end{equation}
which mixes the two fields without any insertion of the meson field.
Adding the standard Yukawa couplings with meson field
$M=\sigma+i\bm\tau\cdot\bm\pi$, the Lagrangian is 
\begin{align}
 \Lag_N={}&\bar\psi_1 i\slashed{D}\psi_1+\bar\psi_2 i\slashed{D}\psi_2
 +\Lag_{m_0}
 \nonumber\\
 &-g_1\left(\bar\psi_1^L M\psi_1^R+\bar\psi_1^R M^\dagger\psi_1^L\right)
 \nonumber\\
 &-g_2\left(\bar\psi_2^R M\psi_2^L+\bar\psi_2^L M^\dagger\psi_2^R\right).
 \label{eq:pdmlag}
\end{align}
In mean field approximation $\langle M \rangle = \sigma$, after diagonalizing the mass matrix, the corresponding masses of the positive- and negative-parity eigenstates are
\cite{detar1989,jido2001,minamikawa2021condensates}
\begin{equation}
 m_\pm(\sigma)=\sqrt{m_0^2+\Big(\frac{g_1+g_2}{2}\Big)^2\sigma^2}
 \mp\frac{|g_1-g_2|}{2}\,\sigma .
 \label{eq:pdmmass}
\end{equation}
The nucleon masses at vacuum are given as 
$m_+=939$~MeV and $m_-=1535$~MeV, which  fix the combinations
$(g_1+g_2)$ and $(g_1-g_2)$ for each choice of $m_0$ with vacuum input
$\sigma=f_\pi=92.4$ MeV.  In Eq.~\eqref{eq:pdmmass}, one easily find that the condensate generates the splitting of the parity partners, while as $\sigma\to0$ both masses approach the degenerate finite mass
$m_0$.  This behavior is illustrated in Fig.~\ref{fig:parity} for
$m_0=500$, $700$, and $900$~MeV: the smaller the chiral invariant mass,
the larger the fraction of the nucleon mass that must be generated by the
condensate, and consequently the stronger the dependence of $m_\pm$ on
$\sigma$. In the limit $m_0\to0$ the naive picture in traditional linear sigma model is recovered.

Support for a substantial chiral invariant component of the baryon mass
comes from several  directions.  The first is
finite-temperature lattice QCD: simulations find that the positive- and
negative-parity nucleon correlators become degenerate across the chiral
crossover, while their common mass remains of the order of the vacuum
nucleon mass rather than dropping toward zero \cite{aarts2015,aarts2017};
the same parity doubling structure is found for hyperons \cite{aarts2019}.
Although a thermal screening mass cannot be identified naively with a
zero-temperature mean-field parameter, these results still indicate the behavior
encoded in Eq.~\eqref{eq:pdmmass}, and it is difficult to reconcile with
a purely condensate-generated baryon mass.  The second comes from QCD sum
rules, which express the nucleon mass in terms of the QCD vacuum
condensates.  Whereas in the standard analyses the mass is dominated by
the chiral condensate $\qq$, repeating the analysis in a hypothetical
vacuum with chiral symmetry restored still yields a large, parity-degenerate nucleon
mass\cite{kimlee2022,lee2023}.  A third indication comes from the skyrmion
crystal approach to dense baryonic matter: in the half-skyrmion phase
that appears above a certain density, the space-averaged chiral
condensate vanishes while the in-medium nucleon mass stays large and
nearly independent of density, again pointing to a mass component
insensitive to the condensate \cite{Ma:2013ooa,Ma:2013ela}.

\subsection{What vacuum phenomenology can and cannot say}
\label{sec:vacuum}

Baryon spectroscopy at vacuum constrains the couplings of the parity doublet but not,
by itself, the invariant mass.  In the minimal model the decay width 
$\Gamma_{N^*(1535)\to N\pi}=67.5\pm19$ MeV is controlled by the same coupling combination that
generates the mass splitting; using the measured width as an input, the
original analyses obtained a small invariant mass, $m_0\simeq270$~MeV
\cite{detar1989,jido2001}.  This apparent tension with the large values
later preferred by dense matter was resolved in
Ref.~\cite{yamazaki2019partner}: once the derivative interactions allowed by
chiral symmetry are included in an extended parity doublet model, both the
$N^*(1535)$ decay width and the nucleon axial charge $g_A\simeq1.27$ are
reproduced for a wide range of $m_0$, up to around $800$~MeV. As for the axial charge of $N^*(1535)$, which is difficult to determine in an experimental way, a QCD lattice simulation with two flavors of dynamical quarks
\cite{Takahashi:2008fy} gives a vanishingly small value. 

An additional aspect of vacuum phenomenology concerns the unusually
large decay width of $\Gamma_{N^*(1535)\to N\eta}= 65\pm25$ MeV, which is comparable to that of
$N^*(1535)\to N\pi$. As emphasized by Olbrich et al.~\cite{Olbrich:2017fsd},
simple flavor-symmetry considerations give
the decay ratio 
$\Gamma[N^*(1535)\to N\eta]$ to $\Gamma[N^*(1535)\to N\pi]$
as small as $\simeq (1/3)\cos^2\theta_P \simeq 0.17$, in marked contrast to the experimental value of approximately
unity, where $\theta_P\simeq-44.6^\circ$ is the pseudoscalar mixing angle in the nonstrange-strange basis. We note that
the smaller phase space for the $N\eta$ channel would suppress this ratio
even further,  It was shown  ~\cite{Olbrich:2017fsd} that this discrepancy 
can be accounted for
by introducing a mesonic U(1)$_A$ breaking interaction, which
selectively enhances the $N^*(1535)\to N\eta$ decay but does not 
contribute the $N\pi$ decay.

Concerning the chiral invariant mass, Olbrich et al.\ quoted
$m_0=(459\pm117)$~MeV from an earlier analysis and noted that other
model studies yielded values ranging approximately from $200$ to
$700$~MeV. Importantly, their description of the large $N\eta$
decay width does not constitute an independent determination of $m_0$.
Thus, while the axial $U(1)_A$ anomaly provides an additional mechanism
in parity-doublet baryon phenomenology, the value of $m_0$ remains
model dependent and is not uniquely fixed by the available vacuum
observables.

Experimental
data of baryon masses and decay widths thus leave $m_0$ essentially undetermined---which is precisely why
dense matter, where the condensate actually decreases and the two components
of the nucleon mass respond differently, becomes the more important laboratory.

\section{Constraints from neutron star observations}
\label{sec:constraints}

NSs are natural laboratories for cold and dense QCD matter.
With typical masses of $1$--$2\msun$ and radii of $10$--$13\,\mathrm{km}$,
the density inside NSs ranges from far below the nuclear saturation
density $n_0$ in the crust to several times $n_0$ in the core.  
Given an EoS that defines pressure $P(\varepsilon)$ as a function of energy density 
\cmh{ $\varepsilon$ }
within a stellar structure, 
the Tolman--Oppenheimer--Volkoff (TOV) equations,
\begin{equation}
 \frac{\dd P}{\dd r}=-\frac{G(\varepsilon+P)(m+4\pi r^3P)}{r^2(1-2Gm/r)},
 \qquad
 \frac{\dd m}{\dd r}=4\pi r^2\varepsilon ,
 \label{eq:tov}
\end{equation}
where $r$ is the distance from the center, $m$ is the mass contained within a sphere of radius $r$, $G$ is the Newton constant,  
yield a unique mass-radius relationship corresponding to that EoS.
Furthermore, the tidal deformability $\Lambda=\tfrac{2}{3}k_2(R/GM)^5$
extracted from binary mergers probes the same pressure through 
the quadrupole Love number $k_2$ and the fifth power of the compactness.  The masses, radii, and tidal deformabilities
delivered by radio timing, X-ray pulse-profile modeling, and
gravitational waves therefore constrain the EoS of dense matter and,
through it, the chiral invariant mass $m_0$.

No single effective model, however, covers the whole density range of an
NS interior.  A hadronic description such as the PDM is
reliable up to roughly $n_B\approx2n_0$, beyond which many-body forces and
possible exotic degrees of freedom become increasingly important, while
at $n_B\gtrsim5n_0$ baryons overlap substantially and quark degrees of
freedom are more appropriate.  The observed similarity of the radii of
stars with different masses moreover disfavors any strong softening of
the EoS and supports a smooth crossover between hadronic and quark
matter \cite{baym2018}.  The analyses reviewed in this section therefore
construct the EoS in the quark--hadron crossover picture: the hadronic
EoS from the PDM at low densities (Sec.~\ref{sec:pdmeos}), an NJL-type
quark EoS at high densities (Sec.~\ref{sec:quark}), and a smooth
interpolation connecting them (Sec.~\ref{sec:crossover}).  The resulting
unified EoSs are then confronted with the NS observations to constrain the chiral invariant mass
$m_0$ (Sec.~\ref{sec:window}).

\subsection{Equation of state from the parity doublet model}
\label{sec:pdmeos}

In Ref.~\cite{hatsuda1989},  with the small input value
$m_0=270$~MeV suggested by the decay properties of the negative parity nucleon $N^*(1535)$, the model produced a
small value of incompressibility, $K_0\simeq143$~MeV.  Later mean-field constructions with
quartic vector meson self-interactions found that
$m_0\gtrsim800$~MeV was required to keep $K_0\lesssim400$~MeV
\cite{zschiesche2007,dexheimer2008}.  The apparent contradiction was
resolved in Ref.~\cite{motohiro2015}, which showed that once a $\sigma^6$
term is introduced in the scalar potential, the empirical value
$K_0\simeq240$~MeV can be reproduced over a relatively wide range
$500\lesssim m_0\lesssim900$~MeV.  Since then, the parity doublet framework and its extensions have been
successfully applied to the study of nuclear and NS matter
\cite{motohiro2015,marczenko2018,yamazaki2019gw,minamikawa2021eos,Gao:2024chh,Gao:2025nkg,Gao:2026scv}.

Here we briefly review the construction of the model based on $\mbox{SU}(2)_L \times \mbox{SU}(2)_R$
chiral symmetry which is used in the analyses below \cite{motohiro2015,minamikawa2021eos}.  The Lagrangian contains the nucleon doublet of Eq.~\eqref{eq:pdmlag}
coupled to the $(\sigma,\bm\pi)$ multiplet and to the $\omega$ and $\rho$
vector mesons introduced through the hidden local symmetry
\cite{hls1985,Bando:1987br,harada2003hls}.  In the
mean-field approximation with uniform meson fields, the total thermodynamic potential of the hadronic phase is
\begin{align}
 \Omega_{\rm PDM}={}&V(\sigma)-V(f_\pi)
 -\frac{1}{2}m_\omega^2\omega^2-\frac{1}{2}m_\rho^2\rho^2
 \nonumber\\
 &-\lambda_{\omega\rho}\,g_{\omega NN}^2 g_{\rho NN}^2\,\omega^2\rho^2
 \nonumber\\
 &-2\sum_{i=\pm}\sum_{\alpha=p,n}\int^{k_F^{i\alpha}}
 \frac{\dd^3p}{(2\pi)^3}\left(\mu_\alpha^*-E_{\bf p}^{i}\right),
 \label{eq:omegapdm}
\end{align}
where $i=\pm$ runs over the parities of the nucleons, i.e.\ both $N(939)$ and
its partner $N^*(1535)$ are included as explicit degrees of freedom, 
the effective chemical potentials 
 $\mu_\alpha^\ast$ ($\alpha = p,n$) 
contain the $\omega$ and $\rho$
mean fields, and $E_{\bf p}^i = \sqrt{ {\bf p}^2 + m_i^2 }$ is the energy. 
Here the scalar potential $V(\sigma)$ includes terms up to
sixth order,
\begin{equation}
 V(\sigma)=-\frac{\bar\mu^2}{2}\sigma^2+\frac{\lambda_4}{4}\sigma^4
 -\frac{\lambda_6}{6}\sigma^6-m_\pi^2f_\pi\sigma .
 \label{eq:potential}
\end{equation}
For NS matter, we include the leptonic contributions to obtain the total
thermodynamic potential \cite{minamikawa2021eos}
\begin{equation}
 \Omega_{\rm H}=\Omega_{\rm PDM}+\sum_{l=e,\mu}\Omega_l ,
 \label{eq:omegaH}
\end{equation}
where $\Omega_l$ ($l=e,\mu$) are the thermodynamic potentials for the
leptons, given by
\begin{equation}
 \Omega_l=-2\int^{k_F^{l}}\frac{\dd^3p}{(2\pi)^3}
 \left(\mu_l-E_{\bf p}^{l}\right).
 \label{eq:omegal}
\end{equation}
The mean fields are determined by the stationary conditions
\begin{equation}
 \frac{\partial\Omega_{\rm H}}{\partial\sigma}
 =\frac{\partial\Omega_{\rm H}}{\partial\omega}
 =\frac{\partial\Omega_{\rm H}}{\partial\rho}=0 .
 \label{eq:stationary}
\end{equation}
We also impose the $\beta$-equilibrium and charge-neutrality conditions,
\begin{align}
 &\mu_e=\mu_\mu=-\mu_Q ,
 \nonumber\\
 &\frac{\partial\Omega_{\rm H}}{\partial\mu_Q}=n_p-n_l=0 ,
 \label{eq:neutrality}
\end{align}
where $\mu_Q$ is the charge chemical potential.  The pressure of the
hadronic matter is then obtained as
\begin{equation}
 P_{\rm H}=-\Omega_{\rm H} .
 \label{eq:pressureH}
\end{equation}
For each value of $m_0$, the parameters are determined from the vacuum
masses and the saturation properties listed in
Tables~\ref{tab:vacuum} and~\ref{tab:saturation}.
\begin{table}[H]
\centering
\caption{Physical inputs in vacuum in units of MeV.}
\label{tab:vacuum}
\begin{tabular}{cccccc}
\hline
\hline
$m_\pi$ & $f_\pi$ & $m_\omega$ & $m_\rho$ & $m_+$ & $m_-$ \\
\hline
$140$ & $92.4$ & $783$ & $776$ & $939$ & $1535$ \\
\hline
\hline
\end{tabular}
\end{table}
\begin{table}[H]
\centering
\caption{Saturation properties used to determine the model parameters:
the saturation density $n_0$, the binding energy $B_0$, the
incompressibility $K_0$, and the symmetry energy $S_0$.}
\label{tab:saturation}
\begin{tabular}{cccc}
\hline
\hline
$n_0~[\mathrm{fm}^{-3}]$ & $B_0$ [MeV] & $K_0$ [MeV] & $S_0$ [MeV] \\
\hline
$0.16$ & $16$ & $240$ & $31$ \\
\hline
\hline
\end{tabular}
\end{table}
For small values of $m_0$, nucleons acquire most of their mass from the chiral condensate, requiring a large scalar coupling, $g_\sigma \propto (g_1+g_2)$. Reproducing nuclear saturation then requires a comparably strong repulsive $\omega$ coupling. For large $m_0$, both couplings are weaker. At densities above $n_0$, the $\sigma$ mean field decreases, whereas the $\omega$ mean field grows with density. Consequently, the balance between scalar attraction and vector repulsion established at saturation is no longer maintained. Models with small $m_0$ and strong couplings therefore become stiff, whereas models with large $m_0$ and weak couplings remain soft.  Then, for NSs with a purely hadronic description, a larger $m_0$
typically leads to smaller radii and a smaller maximum mass
\cite{minamikawa2021eos,gao2025j0614}.

NS matter is strongly neutron rich, so the isovector interactions also play an important role.
 In addition to the $\rho$ meson,
the PDM can be extended to include the lightest isovector--scalar meson
the $a_0(980)$, which lead to a stiffer EOS
\cite{kong2023a0,kong2025hess}. A similar stiffening effect of the
isovector--scalar channel in asymmetric matter was found in relativistic
mean-field studies \cite{miyatsu2022}.  The extended model is constructed
 with the effective nucleon masses as given by
\begin{align}
 m^*_{i \alpha}=\frac{1}{2}\Big[&
 \sqrt{(g_1+g_2)^2(\sigma-\alpha a)^2+4m_0^2}
 \nonumber\\
  &+i\,(g_1-g_2)(\sigma-\alpha a)\Big],
 \label{eq:a0mass}
\end{align}
where  $i = \pm$
labels the parity, $\alpha = p,n$ labels proton and neutron,
and $a$ is the $a_0$ mean field, which vanishes in isospin-symmetric
matter but becomes finite in NS matter.

The isovector part of the nuclear matter EoS is characterized by the symmetry energy and its density dependence.  Expanding it around the saturation density,
\begin{equation}
 S(n_B)=S_0+\frac{L_0}{3}\,\frac{n_B-n_0}{n_0}
 +\frac{K_{\rm sym}}{18}\Big(\frac{n_B-n_0}{n_0}\Big)^2+\cdots,
 \label{eq:symexp}
\end{equation}
the slope parameter $L_0$ controls the pressure of neutron-rich matter
near $n_0$ and therefore correlates strongly with the radii of light NSs.
In the analyses reviewed here, the $\omega^2\rho^2$ mixing term in
Eq.~\eqref{eq:omegapdm} is used to adjust $L_0$ to the empirical value
$L_0=57.7\pm19$~MeV~\cite{li2021}. 
We note that 
there is additional constraint coming 
from the curvature parameter $K_{\rm sym}$ in Eq.~\eqref{eq:symexp}.  In the presence of the $a_0(980)$, $K_{\rm sym}$
is strongly correlated with $m_0$, and the negative values of
$K_{\rm sym}$ favored by recent analyses require
$m_0\gtrsim650$--$700$~MeV \cite{kong2025hess,kong2024npr}.
\begin{figure}[htb]
\centering
\includegraphics[width=1\hsize]{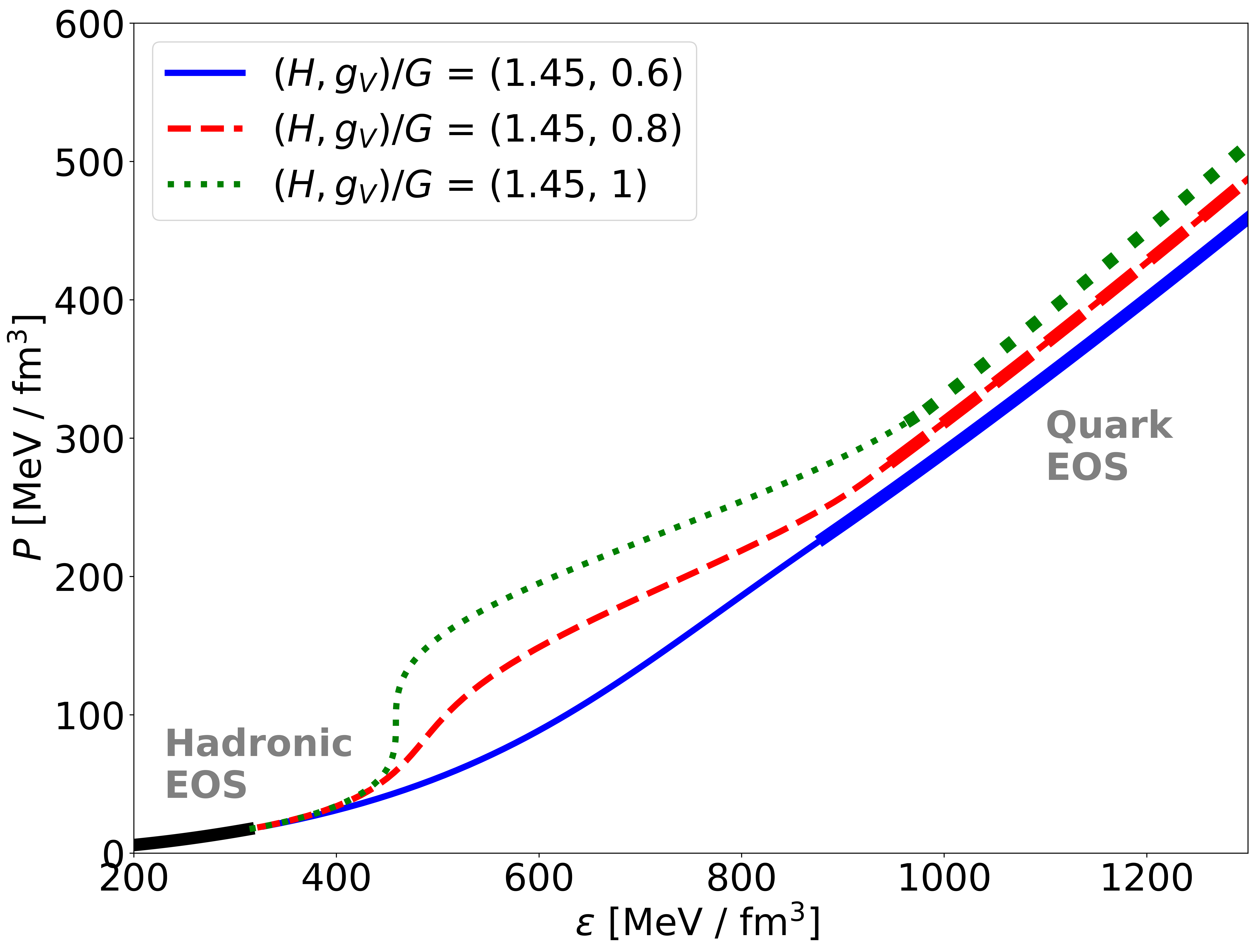}
\includegraphics[width=1\hsize]{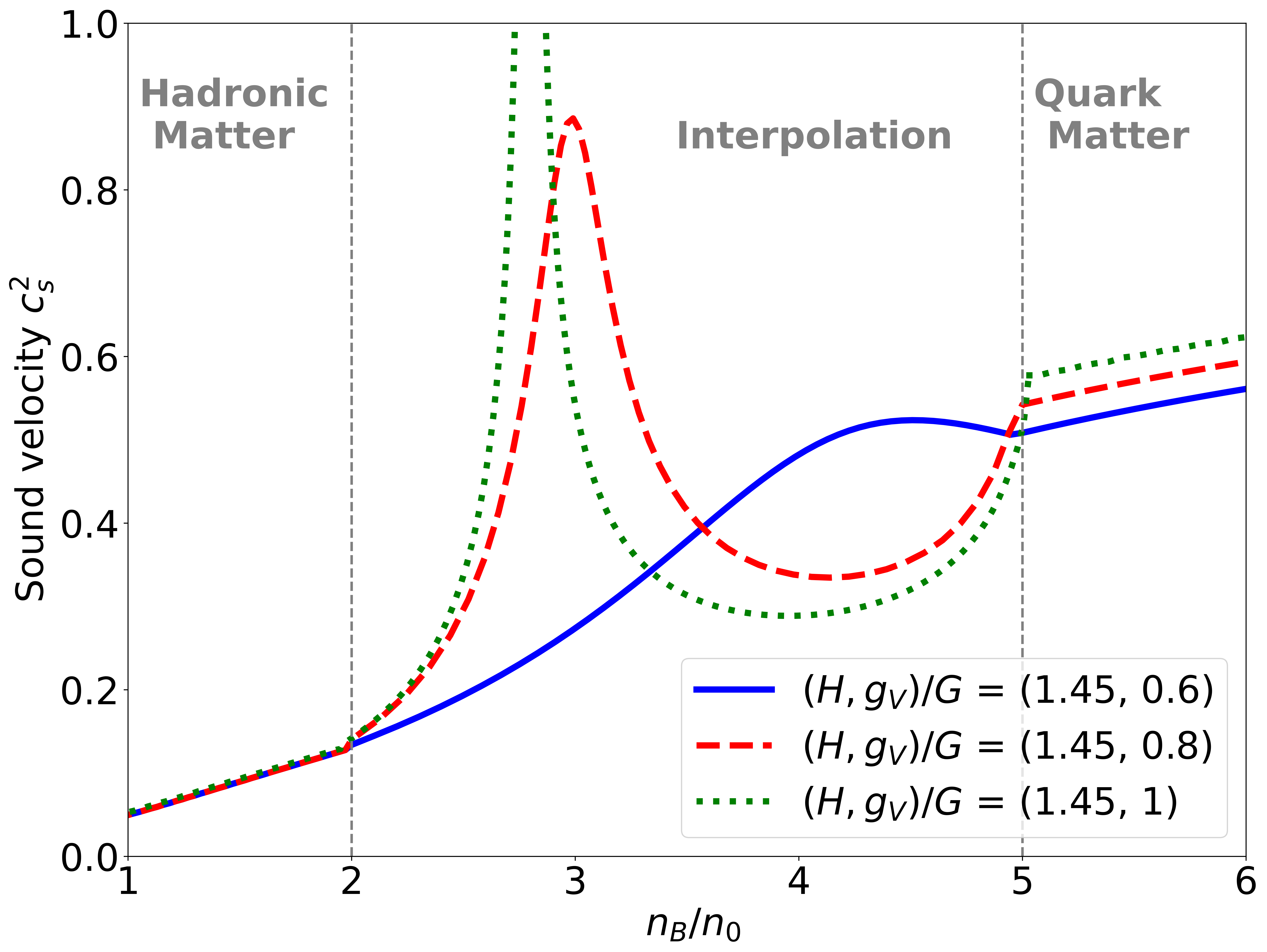}
\caption{
Upper panel: Unified EOS with $m_0 = 800$~MeV (black thick 
curve) for $n_B \le 2 n_0$ 
and the choices of the NJL-type quark model for $(H, g_V)/G$ as $(1.45, 0.6)$ (blue solid thick curve); $(1.45, 0.8)$ (red dashed 
thick curve), and $(1.45, 1.0)$ (green dotted  thick curve) for $n_B \ge 5 n_0$. 
The interpolated region is shown by thin curves. 
Lower panel: Corresponding sound velocity for the EOS shown in the upper panel.
The combination $(H, g_V)/G= (1.45,1)$ is excluded since the sound velocity exceeds the speed of light, $c_s > 1$, in the interpolated region.
}
\label{fig:interpolate}
\end{figure}

\subsection{Equation of state from an NJL-type quark model}
\label{sec:quark}
At densities of several times $n_0$, baryons overlap and quark degrees of
freedom become more important.  In this study, the high-density region is described by a
three-flavor NJL-type quark model with the Lagrangian\cite{minamikawa2021eos,baym2018},
\begin{equation}
 \Lag_{\rm NJL}=\bar q\left(i\gamma^\mu\partial_\mu-\hat m_q\right)q
 +\Lag_\sigma+\Lag_{\rm KMT}+\Lag_{\rm vec}+\Lag_{\rm d},
 \label{eq:njllag}
\end{equation}
containing the chiral four-fermion interaction
\begin{equation}
\Lag_\sigma=G\sum_{A=0}^{8}[(\bar q\tau_Aq)^2+(\bar qi\gamma_5\tau_Aq)^2] , 
\end{equation} 
the Kobayashi--Maskawa--'t~Hooft determinant 
\cite{Kobayashi:1970ji,Kobayashi:1971qz,tHooft:1976snw}
\begin{equation}
   \Lag_{\rm KMT}=-K[\det_f\bar q(1-\gamma_5)q+\det_f\bar q(1+\gamma_5)q] 
\end{equation} 
implementing the $\mathrm{U}(1)_A$ anomaly, 
the vector interaction \cite{Kunihiro:1991qu,Kitazawa:2002jop},
 and the diquark pairing,
\begin{align}
 \Lag_{\rm vec}={}&-g_V(\bar q\gamma^\mu q)(\bar q\gamma_\mu q),
 \nonumber\\
 \Lag_{\rm d}={}&H\!\!\sum_{A,A'=2,5,7}\!\!\big[
 (\bar q\,\tau_A\lambda_{A'}C\bar q^T)(q^TC\tau_A\lambda_{A'}q)
 \nonumber\\
 &\quad
 +(\bar qi\gamma_5\tau_A\lambda_{A'}C\bar q^T)
 (q^TCi\gamma_5\tau_A\lambda_{A'}q)\big],
 \label{eq:njl}
\end{align}
where the SU(3) generators $\tau_A$ and $\lambda_{A'}$ act in flavor and color  spaces. 
The couplings $(G,K)$ are fixed to the Hatsuda--Kunihiro values \cite{hatsudakunihiro1994},
\begin{equation}
G\Lambda^2=1.835 \ , \quad K\Lambda^5=9.29
\end{equation}
with the cutoff
\begin{equation}
\Lambda=631.4 \ \mbox{MeV} , 
\end{equation} 
which are determined so as to reproduce the basic experimental values of hadrons in vacuum,
while $(H,g_V)$---the diquark pairing strength
and the vector repulsion---are treated as phenomenological parameters of
cold dense matter, to be constrained by NSs themselves.  The mean
fields are the chiral condensates $\sigma_f=\langle\bar q_fq_f\rangle$
($f=u,d,s$), the diquark condensates
$d_j=\langle q^TC\gamma_5R_jq\rangle$  ($j=1,2,3$) 
with
$(R_1,R_2,R_3)=(\tau_7\lambda_7,\tau_5\lambda_5,\tau_2\lambda_2)$, and the
quark density $n_q$; they are determined from the coupled gap equations
$\partial\Omega_{\rm NJL}/\partial\sigma_f=
\partial\Omega_{\rm NJL}/\partial d_j=0$
together with beta equilibrium and the electric- and color-neutrality
conditions $n_j=-\partial\Omega_{\rm NJL}/\partial\mu_j=0$ for $j=3,8,Q$.  
The resulting ground state at $n_B\gtrsim5n_0$ is color-flavor-locked quark
matter, with constituent light-quark masses ${\approx}50$--$100$~MeV, strange-quark
mass ${\approx}250$--$300$~MeV and pairing gaps ${\approx}200$--$250$~MeV
\cite{minamikawa2021eos}.  

\subsection{Quark--hadron crossover}
\label{sec:crossover}

The crust at the lowest densities, $n_B\lesssim0.5n_0$, is described by
the Baym--Pethick--Sutherland EoS \cite{bps1971}.  Above the crust we
adopt the three-window picture for the unified EoS \cite{baym2018,Geng:2026hbf}: the
PDM for $0.5n_0\lesssim n_B\leq2n_0$, the NJL quark model for
$n_B\geq5n_0$, and in between an interpolation of the pressure as a
fifth-order polynomial in the baryon chemical potential,
\begin{equation}
 P_I(\mu_B)=\sum_{k=0}^{5}C_k\,\mu_B^k ,
 \label{eq:interp}
\end{equation}
with the six coefficients $C_k$ determined by the boundary conditions
\begin{equation}
 \frac{\dd^nP_I}{\dd\mu_B^n}\bigg|_{\mu_{BL}}
 =\frac{\dd^nP_{\rm H}}{\dd\mu_B^n}\bigg|_{\mu_{BL}},
 \qquad
 \frac{\dd^nP_I}{\dd\mu_B^n}\bigg|_{\mu_{BU}}
 =\frac{\dd^nP_{\rm Q}}{\dd\mu_B^n}\bigg|_{\mu_{BU}},
 \label{eq:boundary}
\end{equation}
for $n=0,1,2$, where $\mu_{BL}$ and $\mu_{BU}$ are the chemical potentials
corresponding to $2n_0$ and $5n_0$
\cite{minamikawa2021eos,gao2025j0614}.  The hadronic description ends at $2n_0$, beyond which many-body forces and possible exotic
degrees of freedom make a purely nucleonic description unreliable.  Interpolated EoS must satisfy thermodynamic stability, $\partial^2P/\partial\mu_B^2\geq0$, and causality,
$c_s^2=\partial P/\partial\varepsilon\leq1$; these conditions constrain the parameter space in the $(H,g_V)$ plane.  Figure~\ref{fig:interpolate} shows the unified EoS for $m_0=800$~MeV with several choices of $(H,g_V)$, together with the corresponding sound velocities.  

\subsection{Observational constraints on the chiral invariant mass}
\label{sec:window}

In this subsection, we summarize the constraints on the possible range of chiral invariant mass from the NS observations.  More and more NS observations are becoming available, providing
stringent constraints on the mass--radius relation of NSs and hence on
the EoS.  The tidal deformability from GW170817 \cite{abbott2018radii}
and the NICER measurement of PSR J0030$+$0451
\cite{miller2019j0030,riley2019j0030} mainly constrain canonical NSs
with masses around $1.4\msun$.  Remarkably, the NICER measurement of PSR
J0740$+$6620 \cite{miller2021j0740,riley2021j0740}, which probes NS
around $2\msun$, suggests a radius similar to those inferred from PSR
J0030$+$0451 and GW170817; keeping the radius nearly unchanged from
$1.4\msun$ to $2\msun$ requires the EoS to be sufficiently stiff in the
intermediate density range.  Further NICER measurements are now becoming
available: PSR J0614$-$3329, with $M=1.44^{+0.06}_{-0.07}\msun$ and
$R=10.29^{+1.01}_{-0.86}$~km \cite{mauviard2025}, and the massive
millisecond pulsar PSR J1614$-$2230, with
$M=1.937^{+0.012}_{-0.013}\msun$ and
$R_{\rm eq}=10.06^{+1.25}_{-0.87}$~km \cite{mauviard2026j1614}, provide
additional constraints on the EoS.
\begin{table}[htbp]
\centering
\caption{Constraints on the chiral invariant mass $m_0$ from
 NS observations in the PDM--NJL crossover
construction with the $a_0(980)$ meson included, at $L_0=57.7$~MeV.  The
basic set denotes GW170817, PSR J0030$+$0451, and PSR J0740$+$6620. }
\label{tab:observations}
\begin{tabular}{@{}lc@{}}
\toprule
Observation set & $m_0$ [MeV] \\
\midrule
Basic set & $580$--$860$ \cite{kong2023a0} \\
Basic set $+$ PSR J0614$-$3329 & $800$--$860$ \cite{gao2025j0614} \\
Basic set $+$ PSR J1614$-$2230 & $750$--$860$ \\
All observations & $800$--$860$ \\
\bottomrule
\end{tabular}
\end{table}
In the analyses below, the $a_0(980)$ meson is included and the slope parameter is fixed to the empirical value $L_0=57.7$~MeV \cite{li2021}; different combinations of
the observations lead to different constraints on $m_0$.

In Ref.~\cite{minamikawa2021eos}, using the same crossover construction
of the PDM and the NJL-type quark model but without the $a_0$ meson,
the basic set of constraints restricted the chiral invariant mass to
$600\lesssim m_0\lesssim900$~MeV.  In that analysis, however, the
$\omega$--$\rho$ mixing was not included, so the slope parameter $L_0$
was an output rather than an input, with values typically larger than
$80$~MeV.

Later, the $a_0(980)$ meson was included and $L_0$ was also treated as a
controlled input with the resultant constraints to $m_0$ is slightly
shifted $580\lesssim m_0\lesssim860$~MeV at $L_0=57.7$~MeV \cite{kong2023a0}.  
We then consider the new observations from NICER, PSR J0614$-$3329 and
PSR J1614$-$2230, which change the constraint.  The most stringent
 constraint comes from the measurement of PSR J0614$-$3329
\cite{mauviard2025}.  Its
small radius at the canonical mass $1.44\msun$ eliminates the lower half of
the window of Ref.~\cite{kong2023a0}: requiring simultaneous consistency
with basic set within $1\sigma$ yields
\begin{equation}
 800~\mathrm{MeV}\lesssim m_0\lesssim860~\mathrm{MeV},
 \label{eq:j0614range}
\end{equation}
raising the lower bound by roughly $220$~MeV in a single step
\cite{gao2025j0614}.  The result is robust against the choice of the
interpolation window: moving the lower matching density to $1.5n_0$ or
$2.5n_0$ changes the upper edge but leaves the lower edge stable at
$790$--$800$~MeV \cite{gao2025j0614}.  Taken at face value,
Eq.~\eqref{eq:j0614range} 
suggests that at least about $85\%$ of the
nucleon mass is chiral invariant: the nucleon loses only a small fraction of
its mass when chiral symmetry is restored.
\begin{figure}[htbp]
\centering
\includegraphics[width=1\hsize]{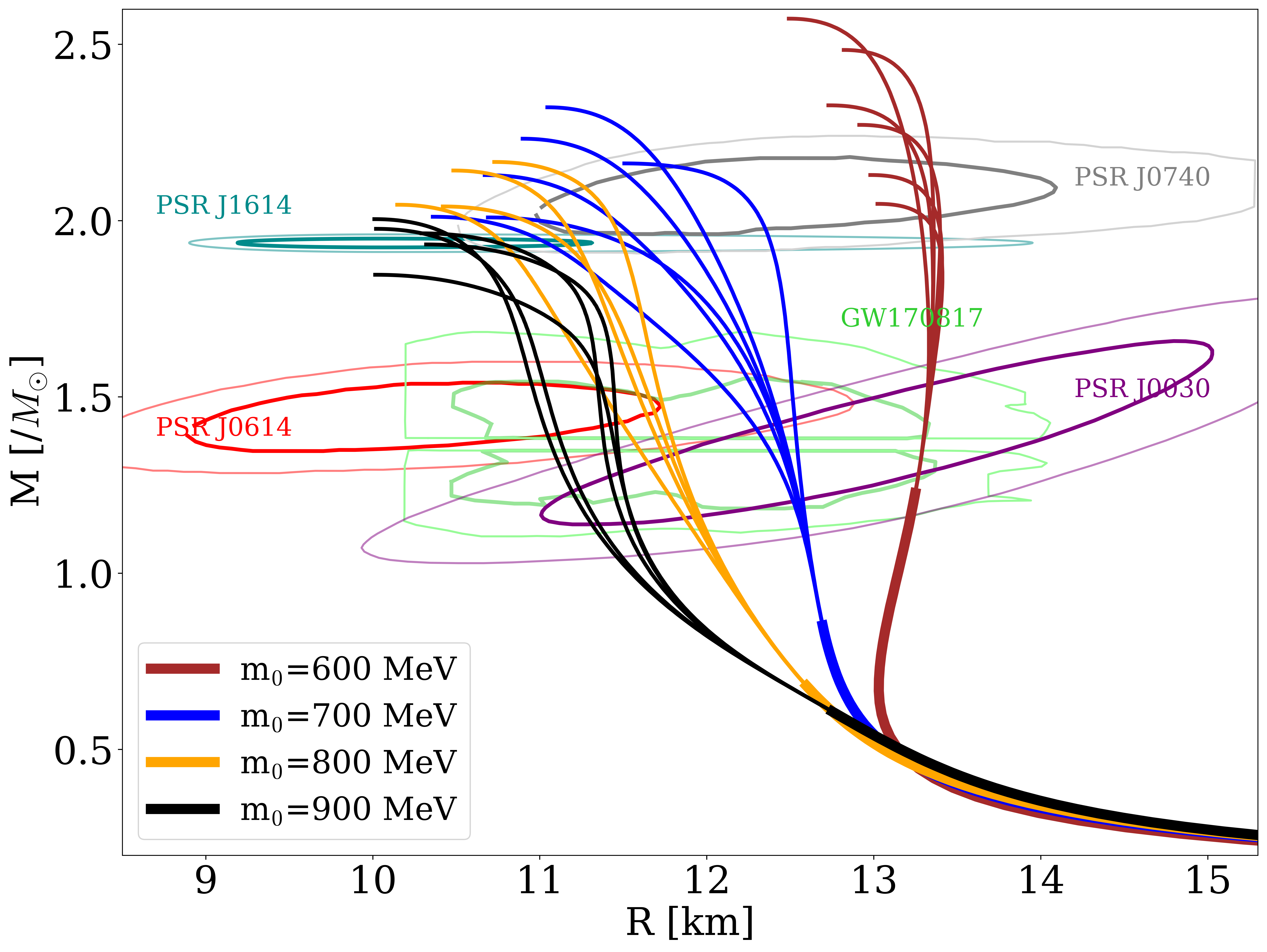}
\caption{
$M$–$R$ relation for unified EOS with several choices of $m_0$, interpolated with different quark matter EOS. The thick curves indicate the density region where the hadronic EOS is applied (up to $2n_0$) for $m_0 = 600$ MeV (brown curve), $700$ MeV (blue curve), $800$ MeV (orange curve), and $900$ MeV (black curve). Observational constraints are shown as contours from PSR J0740+6620 (grey), PSR J0030+0451 (purple), GW170817 (green), and the latest measurement of PSR J0614-3329 (red).
}
\label{fig:mr}
\end{figure}

\begin{figure*}[htb]
\centering
\begin{tikzpicture}[baseline=(current bounding box.center)]
\begin{feynman}
    \vertex (qi) at (-1.9, 1.1) {\( q \)};
    \vertex (qo) at ( 1.9, 1.1) {\( q \)};
    \vertex (di) at (-1.9,-1.1) {\( d \)};
    \vertex (do) at ( 1.9,-1.1) {\( d \)};
    \vertex [dot] (v1) at (0, 1.1) {};
    \vertex [dot] (v2) at (0,-1.1) {};
    \diagram*{
        (qi) -- [fermion] (v1) -- [fermion] (qo),
        (di) -- [charged scalar] (v2) -- [charged scalar] (do),
        (v1) -- [gluon, edge label'=\( g \)] (v2),
    };
    \node at (0,-1.9) {(a)};
\end{feynman}
\end{tikzpicture}
\hspace{0.8cm}\( \Longrightarrow \)\hspace{0.8cm}
\begin{tikzpicture}[baseline=(current bounding box.center)]
\begin{feynman}
    \vertex (qi) at (-1.9, 1.1) {\( q \)};
    \vertex (qo) at ( 1.9, 1.1) {\( q \)};
    \vertex (di) at (-1.9,-1.1) {\( d \)};
    \vertex (do) at ( 1.9,-1.1) {\( d \)};
    \vertex [square dot] (v) at (0,0) {};
    \diagram*{
        (qi) -- [fermion] (v) -- [fermion] (qo),
        (di) -- [charged scalar] (v) -- [charged scalar] (do),
    };
    \node [right=4pt of v] {\( G_{qd},\ G_{qd}^{(2)} \)};
    \node at (0,-1.9) {(b)};
\end{feynman}
\end{tikzpicture}
\caption{
Chiral invariant quark--diquark interaction reduced from the one-gluon exchange. 
}
\label{fig:oge}
\end{figure*}
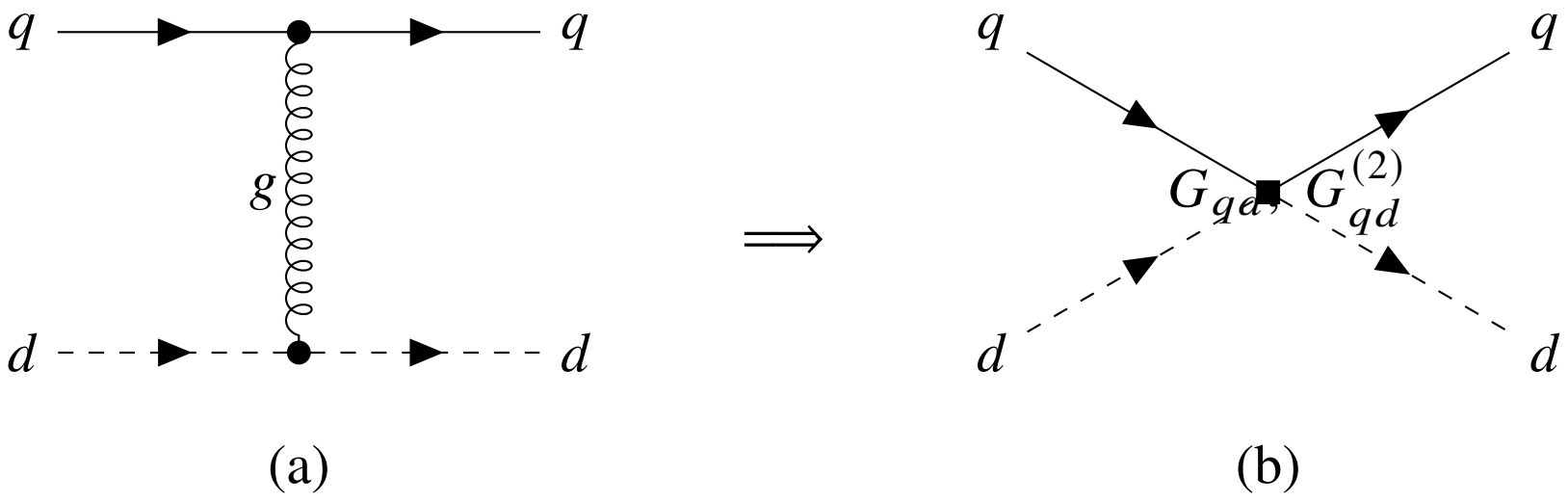

The newest input is the pulse-profile
measurement of the massive millisecond pulsar PSR J1614$-$2230 with NICER,
XMM-Newton, and Chandra data, which gives
$R_{\rm eq}=10.06^{+1.25}_{-0.87}$~km at
$M=1.937^{+0.012}_{-0.013}\msun$ \cite{mauviard2026j1614}---the second
most massive pulsar with a measured radius, and a remarkably compact one.
A first estimate in the crossover model gives
$750\lesssim m_0\lesssim860$~MeV when PSR J1614$-$2230 is combined with
the basic set.
Combining all of the observations leaves the window of
Eq.~\eqref{eq:j0614range}, $800$--$860$~MeV, unchanged.
Table~\ref{tab:observations} summarizes the constraints on $m_0$
obtained from successive combinations of the observations.

We note that the results summarized above depend on the meson content of
the hadronic model, on the slope parameter $L_0$, which can be regarded
as an adjustable input \cite{gao2024hess,gao2025j0614}, and on the
adopted interpolation procedure.  These choices introduce some ambiguity
into the quoted windows.  Nevertheless, all of the analyses support the
conclusion that a large part of the nucleon mass originates from the
chiral invariant mass, which persists even after chiral symmetry is
restored.  In all these hadronic descriptions, however, $m_0$ is a
phenomenological input, and its microscopic origin remains to be
clarified.  In the next section, we introduce a quark--diquark model in
which the chiral invariant mass and the parity doublet structure are
generated from the underlying quark and diquark dynamics.

\section{Microscopic origin: a chiral quark--diquark model}
\label{sec:diquark}

\subsection{Diquarks as a parity doublet}
\label{sec:diquarkdoublet}

In the traditional hadronic PDM, chiral invariant mass $m_0$ is always treated as phenomenological parameter and the  physical 
origin still remain unclear.  A microscopic realization was proposed in
Ref.~\cite{gao2026quarkdiquark}, in which both the chiral invariant mass and the parity doublet structure
emerge from the underlying quark-diquark structure.  Studies in Lattice QCD, Dyson--Schwinger methods, and hadron phenomenology support a picture in which two quarks form a compact color-antitriplet correlation, with the scalar ``good'' diquark ($J^P=0^+$) the most strongly correlated channel
\cite{anselmino1993,maris2003,barabanov2021}, and NJL-type quark--diquark
models based on this picture describe baryons as quark--diquark bound
states \cite{buck1992,ishii1995,Qiu:2026kde}.  Since the diquark is a colored object,
its mass and its binding to the third quark are generated by
the non-Abelian gluon dynamics. Even after the chiral symmetry is restored, the corresponding interaction together with the chiral invariant mass of the diquark from gluon dynamics still remain.
Motivated by such kind of considerations,  we constructed the spin-zero
color-antitriplet diquarks built from right- and left-handed quarks\cite{harada2020diquark},
\begin{align}
 (d_R)_{a,\alpha}&=\epsilon_{abc}\,\epsilon_{\alpha\beta\gamma}
 \big(q_R^{b,\beta}\big)^TC\,q_R^{c,\gamma},
 \nonumber\\
 (d_L)_{a,i}&=\epsilon_{abc}\,\epsilon_{ijk}
 \big(q_L^{b,j}\big)^TC\,q_L^{c,k},
 \label{eq:diquarks}
\end{align}
where $a,b,c$ denote the color indices, $\alpha,\beta,\gamma$ and $i,j,k$ the flavor indices for right and left chiral symmetries, respectively, and the summation over repeated indices are understood. 
These diquarks 
transform as $(\bar{\bm3},\bm1)$ and $(\bm1,\bar{\bm3})$ under
$\mathrm{SU}(3)_R\times\mathrm{SU}(3)_L$.  The parity eigenstates are the scalar and  pseudoscalar combinations
\begin{equation}
 S=\tfrac{1}{\sqrt2}\,(d_R-d_L)\ \ (0^+),\qquad
 P=\tfrac{1}{\sqrt2}\,(d_R+d_L)\ \ (0^-) .
 \label{eq:SP}
\end{equation}
They form a parity doublet of diquarks which can share a common chiral invariant
mass $m_d$ even 
after chiral symmetry is restored.  

\subsection{Four-body quark--diquark interaction from one-gluon exchange}
\label{sec:oge}

The quark and the diquark are bound into a baryon through the one-gluon exchange interaction which exists even after chiral symmetry is restored. The quarks couple to gluon through the quark vector current  $\bar{q}_\alpha\gamma_\mu T^Aq_\alpha$ ($\alpha = L,R$), 
where $T_A$ is the color generator, while the diquarks through $i\,d^\dagger_\beta \bar T^A\!\overleftrightarrow{\partial_\mu}d_\beta$ ($\beta=L,R$).
We note that both the interaction terms conserve the chirality. 
Approximating
the gluon propagator by a contact term, as in NJL-type models, the
exchange reduces to
\begin{align}
 \Lag_{\rm OGE}\ \propto\ & -g_{\rm eff}^2\,
 \big(\bar{q}_\alpha\,\gamma_\mu T^Aq_\alpha\big)
 \big(i\,d^\dagger_\beta\bar T^A\!\overleftrightarrow{\partial^\mu}d_\beta\big), \notag\\
& \qquad\qquad\qquad\qquad (\alpha,\beta = L,R) \ ,
 \label{eq:oge}
\end{align}
and projection onto the attractive color-singlet quark--diquark channel
gives chiral invariant four-body interactions \cite{gao2026quarkdiquark},
as illustrated in Fig.~\ref{fig:oge}.
Two independent chiral structures appear: a quark can pair with the
diquark of the same chirality ($\alpha = \beta$,  coupling $G_{qd}$) or with the diquark of the opposite chirality ( $\alpha \neq \beta$,  coupling $G_{qd}^{(2)}$) (See details in Ref.~\cite{gao2026quarkdiquark}). 
Since we are considering the chiral symmetry restored phase, these parameters do not 
depend on the chiral order parameter.

\subsection{Composite baryons and the mirror structure}
\label{sec:composites}

After contracting the color indices of the quark and diquark fields, we define
color-singlet spin $\frac{1}{2}$ composite baryon fields.  Pairing quarks and diquarks with the same chirality, for example, $(q_R)^{a,\alpha}(d_R)_{a,\beta}$, gives rise to the composite field $\mathcal B$, which transforms under the chiral representation $(\bm 8,\bm 1)\oplus(\bm 1,\bm 8)$. In contrast, pairing quarks and diquarks with opposite chiralities, for example, $(q_R)^{a,\alpha}(d_L)_{a,i}$, gives rise to the field $\psi$, which transforms under $(\bm 3,\bar{\bm 3})\oplus(\bar{\bm 3},\bm 3)$.  For each  representation 
there exist two independent interpolating operators with opposite Dirac
chirality, so each sector contains a field and its parity partner
\cite{gao2026quarkdiquark}.  The two chiral representations and the corresponding mirror
assignment naturally come from the quark--diquark structure.

The baryon masses are computed with the auxiliary-field method. In our construction, even when chiral symmetry is restored and quarks become massless, diquarks can still have a  invariant mass $m_d$, because their mass originates from gluon dynamics and therefore persists even in the chiral restored phase.  For massless quarks and vanishing chiral order parameter, the one-loop quark--diquark
self-energy of the composite fields involves two loop functions, the
diquark tadpole $T_d$ and the vector function $\Pi_V$,
\begin{align}
 T_d&=i\!\int\!\frac{\dd^4k}{(2\pi)^4}\,
 \frac{1}{(P-k)^2-m_d^2},
 \nonumber\\
 \slashed{P}\,\Pi_V&=i\!\int\!\frac{\dd^4k}{(2\pi)^4}\,
 \frac{\slashed{k}}{k^2\left[(P-k)^2-m_d^2\right]},
 \label{eq:loops}
\end{align}
evaluated with a three-momentum cutoff $\Lambda$.  Counting chiralities
shows that the diagonal $\bar{\mathcal B}_1\mathcal B_1$ channels cannot
develop a mass term for massless quarks; a mass arises only from the
off-diagonal $\bar{\mathcal B}_1\mathcal B_2$ mixing, in which the
$\gamma^\mu$ of the derivative vertex connects opposite Dirac chiralities.
The loop generates the kinetic normalizations
$Z_1=(C_{qd}G_{qd})^2T_d$ and $Z_3=-\Pi_V$ together with the off-diagonal
mass term, and the effective Lagrangian takes the parity-doublet form
\begin{align}
 \Lag_{\rm eff}={}&Z_1\,\bar{\mathcal B}_1i\slashed{\partial}\mathcal B_1
 +Z_3\,\bar{\mathcal B}_2i\slashed{\partial}\mathcal B_2
 \nonumber\\
 &-\left(C_{qd}+Z_2T_d\right)
 \left(\bar{\mathcal B}_1\mathcal B_2+\bar{\mathcal B}_2\mathcal B_1\right),
 \label{eq:leff}
\end{align}
with $Z_2=C_{qd}G_{qd}$, where $C_{qd}$ is the normalization constant of
the auxiliary fields.  After canonical normalization the physical
composite mass is \cite{gao2026quarkdiquark}
\begin{equation}
 M_{\mathcal B}
 =\frac{1+G_{qd}\,T_d}{G_{qd}\sqrt{-T_d\,\Pi_V}},
 \label{eq:compositemass}
\end{equation}
and the same expression with $G_{qd}\to G_{qd}^{(2)}$ holds in the crossed
sector for $\psi$ field.  This mass is finite for massless quarks and contains no chiral
order parameter; its scale is set jointly by the chiral invariant diquark mass
$m_d$, the coupling $G_{qd}$, and the cutoff.  
The two invariant masses obtained in this way, $\mBzero$ for the
$\mathcal B$ sector and $\mpsizero$ for the $\psi$ sector, replace the
single phenomenological $m_0$ of the hadronic model.

\subsection{Baryon mass matrix and fit to the octet spectrum}
\label{sec:fit}

The quarks and diquarks are then coupled to the meson field 
$\tilde{\Sigma}\sim(\bar{\bm3},\bm3)$ with
$\langle \tilde{\Sigma}\rangle=\mathrm{diag}(\alpha,\alpha,\gamma)$ in the mean-field approximation, where $\gamma$ correspond to strange quark chiral condensate.  One- and
two-loop diagrams in which the chirality flips along a quark or diquark
line induce the mixings between the $\mathcal B$ and $\psi$ sectors.  In
the basis $(\mathcal B_1,\mathcal B_2,\psi_1,\psi_2)$ the nucleon mass
matrix is \cite{gao2026quarkdiquark}
\begin{equation}
 \mathcal M_N=
 \begin{pmatrix}
 0 & \mBzero & g_1^s\alpha & y_1\gamma\\
 \mBzero & 0 & y_1\gamma & g_2^s\alpha\\
 g_1^s\alpha & y_1\gamma & g_1^a\alpha & \mpsizero\\
 y_1\gamma & g_2^s\alpha & \mpsizero & g_2^a\alpha
 \end{pmatrix}.
 \label{eq:massmatrix}
\end{equation}
The $\Sigma$ and $\Xi$ baryon channels have similar mass matrices, in which the
positions of $\alpha$ and $\gamma$ follow from the flavor structure of the
quark-line diagrams. The 
current quark masses enter through the shifts
$\alpha\to\alpha+c_im_u$ and $\gamma\to\gamma+c_im_s$.  Since the
invariant masses and the couplings $g^s_{1,2}$ and $y_1$ appear only in
off-diagonal entries, the traces of the nucleon and cascade matrices are
equal, $\operatorname{Tr}\mathcal M_N=\operatorname{Tr}\mathcal M_\Xi
=(g_1^a+g_2^a)\,\alpha$, for any values of the condensates
\cite{gao2026quarkdiquark}.

The model contains two invariant masses $(\mBzero,\mpsizero)$,  which are  treated as
external parameters.
The remaining seven 
couplings are fitted to 10
data: the masses of $N(939)$, $N(1440)$, $N(1535)$, $N(1650)$,
$\Sigma(1193)$, $\Sigma(1660)$, $\Sigma(1750)$, and $\Xi(1318)$, together
with the two nucleon sigma terms,
$\sigma_{sN}^{\rm exp}=44.9\pm6.4$~MeV and
$\sigma_{\pi N}^{\rm exp}=45\pm15$~MeV \cite{durr2016,hoferichter2015}.
The best fit, $\chi^2/N_{\rm dof}=0.46$, is reached at
$ (\mBzero,\mpsizero)=(500,200)$ MeV.
The model reproduces all eight mass inputs with the correct mass
ordering $m_N<m_\Sigma<m_\Xi$, and gives
$\sigma_{\pi N}\simeq38$~MeV and $\sigma_{sN}\simeq45$~MeV, consistent
with lattice calculations~\cite{FlavourLatticeAveragingGroupFLAG:2024oxs,Durr:2015dna,Yang:2015uis,Abdel-Rehim:2016won,Bali:2016lvx,Yamanaka:2018uud}.

\subsection{Chiral restoration and the inverted mass hierarchy}
\label{sec:restoration}

\begin{figure*}[htb]
  \centering
  \includegraphics[width=1\hsize]{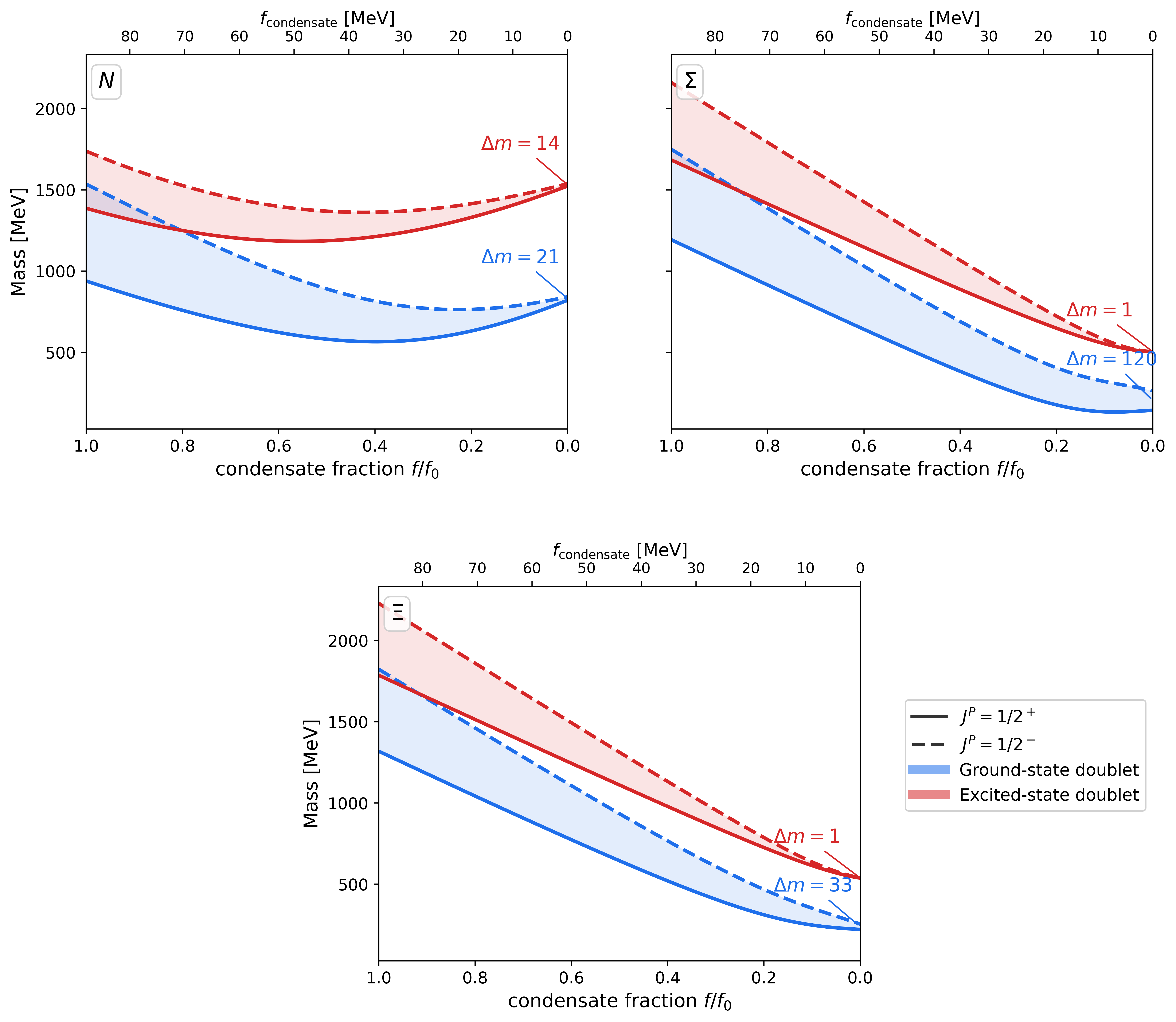}
  \caption{
   Behavior of baryon masses toward chiral 
  restoration in the quark--diquark model.  Parity doubling
  becomes nearly exact as  $f/f_0 \to 0$, 
  with the restored nucleon doublet at
  ${\simeq}830$~MeV and the restored $\Sigma$ and $\Xi$ doublets below it.
  The inverted hierarchy can in principle be tested by lattice QCD studies
  of baryon parity doubling at finite temperature.}
  \label{fig:restored}
\end{figure*}

To study the case of chiral symmetry restoration, we decompose each entry of the mass matrices into a condensate-dependent part and an explicit symmetry-breaking part. We then gradually reduce the condensate part according to $f\to x f_0$ with $x\to0$, while keeping the explicit symmetry-breaking contributions unchanged. Figure~\ref{fig:restored} shows the masses of the positive- and negative-parity $N$, $\Sigma$, and $\Xi$ eigenstates as functions of the condensate fraction $x=f/f_0$. Parity doubling becomes nearly exact in all baryon channels as $x\to0$, with the residual splittings indicated in the figure. However, the restored masses remain different among the $N$, $\Sigma$, and $\Xi$ baryons because the explicit strange-quark breaking contributes differently to each baryon mass matrix
\cite{gao2026quarkdiquark}.

In the nucleon channel, the strange-quark contribution enters through the
$\mathcal B$--$\psi$ mixing $y_1\gamma$, whose explicit-breaking remainder
$Y_1 = y_1\left[(\gamma - f_0) + c_2 m_s \right] \simeq 1.17$~GeV 
survives restoration.  The
restored nucleon spectrum consists of two degenerate parity doublets at
\begin{align}
 m_N^{\rm rest,\mp}
&=\sqrt{Y_1^2+\tfrac14\big(\mBzero-\mpsizero\big)^2}
\mp\tfrac12\big(\mBzero+\mpsizero\big)
 \nonumber\\
&\simeq0.83~\text{and}~1.53~\mathrm{GeV},
 \label{eq:restoredN}
\end{align}
separated by exactly $\mBzero+\mpsizero=700$~MeV and remaining almost
maximally mixed between the two chiral representations.  The restored
ground-state doublet, built from $N(939)$ and $N(1535)$, sits at
${\simeq}830$~MeV.  It is lifted far above both bare invariant masses $ (\mBzero,\mpsizero)=(500,200)$ MeV by the strange-quark contribution.

The hyperon channels behave differently.  In the $\Sigma$ channel all
$\mathcal B$--$\psi$ mixing entries are proportional to the small
explicit-breaking remainders, so the restored spectrum changed to the two invariant
masses directly: an almost pure $\psi$ doublet at $\mpsizero=200$~MeV and
an almost pure $\mathcal B$ doublet at $\mBzero=500$~MeV.  Similar to the $\Xi$ baryon channel.  The mass hierarchy is therefore inverted after restoration: the $\Sigma$ and $\Xi$ doublets become lighter
than the nucleon doublets.  This pattern originates from the
$\mathrm{U}(1)_A$-breaking coupling that ties the light $[ud]$ diquark
inside the nucleon to the strange-quark component of
$\langle\Sigma\rangle$.  In the exact three-flavor chiral limit, all
twelve octet states collapse onto two universal parity doublets located
at $\mpsizero$ and $\mBzero$.  

\section{Summary and outlook}
\label{sec:summary}

In this review, we have discussed the origin of the nucleon mass from
the viewpoint of chiral symmetry.  The nucleon mass consists of two
conceptually distinct components: a chiral variant part generated by the
spontaneous breaking of chiral symmetry, and a chiral invariant part
that survives even 
when the symmetry is restored.  The parity doublet model
expresses this decomposition in terms of a single parameter, the chiral
invariant mass $m_0$: the chiral condensate splits the nucleon $N(939)$
and its parity partner $N^*(1535)$, while the two states become
degenerate at $m_0$ when the condensate vanishes.  Lattice QCD
simulations of baryon parity doubling at finite temperature, QCD
sum-rule analyses in the chiral restored vacuum, and the skyrmion
crystal approach all support a substantial chiral invariant component of
the nucleon mass.  However, baryon properties at vacuum and nuclear saturation
properties alone cannot determine its value, and the decisive
information comes from NS observations.

To constrain $m_0$, we have constructed the unified EoS in which
hadronic matter is described by the PDM including the $a_0(980)$ meson
with the slope parameter fixed to $L_0=57.7$~MeV, quark matter is
described by an NJL-type model, and the two are connected through a
quark--hadron crossover \cite{baym2018}.  In this description, a larger
$m_0$ implies weaker $\sigma$ and $\omega$ couplings after the fit to
nuclear saturation, and hence a softer EoS at supranuclear densities and
smaller NS radii; the measured masses, radii, and tidal deformabilities
therefore translate directly into bounds on $m_0$.  The constraints from
GW170817 and the NICER pulsars PSR J0030$+$0451 and PSR J0740$+$6620
give $580\lesssim m_0\lesssim860$~MeV \cite{kong2023a0}.  The small
radius of PSR J0614$-$3329 raises the lower bound and sharpens the
window to $800\lesssim m_0\lesssim860$~MeV \cite{gao2025j0614}, and the
newest measurement of the massive pulsar PSR J1614$-$2230 independently
gives $750\lesssim m_0\lesssim860$~MeV.  Taken together, the
observations restrict the chiral invariant mass to $800$--$860$~MeV,
implying that a large fraction of the nucleon mass is insensitive to the
chiral condensate.

The chiral quark--diquark model provides a microscopic realization of
this picture \cite{gao2026quarkdiquark}.  In this model, the scalar
($0^+$) and pseudoscalar ($0^-$) diquarks form a parity doublet of their
own: chiral symmetry forbids a mass difference between them, and their
common invariant mass is generated by gluon dynamics.  The quark and the
diquark are bound into a baryon by chiral invariant four-body
interactions whose structure is obtained from one-gluon exchange, and
the resulting composite baryons remain massive even for massless quarks,
with the mass scale set jointly by the invariant diquark mass, the
quark--diquark coupling, and the cutoff.  The two chiral
representations, $(\bm8,\bm1)\oplus(\bm1,\bm8)$ and
$(\bm3,\bar{\bm3})\oplus(\bar{\bm3},\bm3)$, and the mirror assignment,
which are assumed in the hadronic PDM, follow automatically from the
quark--diquark structure, and the two invariant masses $\mBzero$ and
$\mpsizero$ are outputs of the dynamics rather than phenomenological
inputs.  A fit to the octet baryon spectrum and the nucleon sigma terms
selects $(\mBzero,\mpsizero)=(500,200)$~MeV, at which the model
reproduces all eight mass inputs with the correct ordering
$m_N<m_\Sigma<m_\Xi$ in both parity sectors and predicts sigma terms
consistent with lattice determinations.

When the chiral condensate is reduced to zero with the current quark
masses fixed, parity doubling becomes nearly exact in all flavor
channels, while the explicit strange-quark breaking leaves a
characteristic imprint on the restored spectrum.  In the nucleon channel, the surviving  mixing between ${\mathcal B}$ and $\psi$ caused by 
strange-quark  mass 
lifts the restored doublets
to ${\simeq}830$ and ${\simeq}1530$~MeV, far above both bare invariant
masses.  In the $\Sigma$ and $\Xi$ channels, the mixing is controlled by
the small light-quark masses, so the restored doublets settle near the
bare invariant masses, around $200$--$240$ and $500$--$540$~MeV; the
mass hierarchy is thus inverted, with the hyperon doublets lighter than
the nucleon doublets.  The restored nucleon ground-state doublet at
${\simeq}830$~MeV agrees with the window $800$--$860$~MeV selected by
the NS observations.  These two determinations rest on entirely
different physics---NS radii on one side, 
baryon spectroscopy and
sigma terms  at vacuum  on the other---and their agreement supports the picture in
which the dominant part of the nucleon mass originates from gluon
dynamics and persists after chiral symmetry restoration.

Several directions remain for future work.  On the observational side,
independent confirmations of the small radii of PSR J0614$-$3329 and PSR
J1614$-$2230, as well as additional radius measurements, will further
constrain the window for $m_0$.  On the theoretical side, the present
quark--diquark model has been applied only to the baryon properties in the vacuum; extending it to construct the
NS EoS directly from the quark--diquark dynamics and to study the
effects of hyperons, whose restored doublets are predicted to be light.
The inverted mass hierarchy can also be tested by lattice QCD studies of
nucleon and hyperon parity doubling at finite temperature
\cite{aarts2015,aarts2017,aarts2019}.  Moreover, only the scalar and
pseudoscalar (``good'') diquarks are included as a first step;
incorporating the axial-vector (``bad'') diquark will extend the
framework to the decuplet baryons such as the $\Delta$ resonance.  The
parity doublet structure of the diquarks can also be applied to singly
heavy baryons, in which a heavy quark and a light diquark form the
baryon, as studied in Ref.~\cite{harada2020diquark}.

\section*{Acknowledgements}
This work is supported by JSPS KAKENHI Grant Nos. 26K17147 (B. G), 23H05439 and 24K07045 (M. H.), 24K07050 and 21K03573 (A. H.), and 24K07049 (T. K.).

\section*{Data Availability Statement}
The data supporting the findings of this study are available from the corresponding author upon reasonable request.

\footnotesize
\bibliographystyle{unsrt}
\bibliography{chiral_ns_review}

\end{document}